\documentclass[twocolumn,amsmath,trackchanges,fleqn]{aastex702}

\usepackage{graphicx}	% Including figure files
\usepackage{mathrsfs}
\usepackage{amsmath}	% Advanced maths commands
\usepackage{bm}
\usepackage{tikz}
\usepackage{amssymb}	% Extra maths symbols
\usepackage{enumitem}   %FJ: for itemization without bullets and indents
\usepackage{soul} % FJ, for strike through text
\usepackage[hang]{footmisc}
\newcommand{\SatGen}{{\tt SatGen}\,}
\newcommand{\hmf}{{\tt hmf}\,}

\newcommand{\eq}[1]{eq.~(\ref{eq:#1})}

\newcommand{\Eq}[1]{Eq.~(\ref{eq:#1})}

\newcommand{\se}[1]{Section \ref{sec:#1}}
\newcommand{\app}[1]{Appendix \ref{app:#1}}
\newcommand{\Fig}[1]{Fig.~\ref{fig:#1}}
\newcommand{\Figs}[1]{Figs.~\ref{fig:#1}}

\newcommand{\be}{\begin{equation}}
\newcommand{\ee}{\end{equation}}
\newcommand{\bad}{\begin{equation} \begin{aligned}}
\newcommand{\ead}{\end{aligned} \end{equation}}

\newcommand{\Msun}{M_\odot}

\newcommand{\kpc}{\,{\rm kpc}}
\newcommand{\pc}{\,{\rm pc}}
\newcommand{\Gyr}{\,{\rm Gyr}}
\newcommand{\yr}{\,{\rm yr}}
\newcommand{\s}{\,{\rm s}}
\newcommand{\Hz}{\,{\rm Hz}}

\newcommand{\g}{\,{\rm g}}
\newcommand{\kms}{\,{\rm km/s}}
\newcommand{\erg}{\,{\rm erg}}

\newcommand{\rhoc}{\rho_{\rm crit}}

\newcommand{\rhodm}{\rho_{\rm dm}}

\newcommand{\Mv}{M_{\rm vir}}
\newcommand{\Mbh}{M_{\rm bh}}

\newcommand{\Ms}{M_{\star}}

\newcommand{\Md}{M_{\rm d}}

\newcommand{\Mi}{M_{\rm i}}
\newcommand{\Mf}{M_{\rm f}}
\newcommand{\Mfd}{M_{\rm f,d}}

\newcommand{\Mfdm}{M_{\rm f,dm}}
\newcommand{\Mdm}{M_{\rm dm}}

\newcommand{\MUV}{M_{\rm UV}}

\newcommand{\md}{m_{\rm d}}
\newcommand{\mbh}{m_{\rm bh}}

\newcommand{\fc}{f_c}

\newcommand{\epsSF}{\epsilon_{\rm SF}}
\newcommand{\Rv}{R_{\rm vir}}

\newcommand{\rd}{r_{\rm d}}

\newcommand{\Rhalf}{R_{\rm 1/2}}
\newcommand{\rs}{r_{\rm s}}
\newcommand{\Rs}{R_\star}
\newcommand{\rSF}{r_{\rm SF}}

\newcommand{\rQmin}{r_{Q_{\rm min}}}
\newcommand{\Qmin}{Q_{\rm min}}

\newcommand{\LUV}{L_{\rm UV}}

\newcommand{\Vc}{V_{\rm circ}}
\newcommand{\Vcd}{V_{\rm circ,d}}
\newcommand{\Vcdm}{V_{\rm circ,dm}}

\newcommand{\Vv}{V_{\rm vir}}

\newcommand{\Jd}{J_{\rm d}}
\newcommand{\jd}{j_{\rm d}}
\newcommand{\Jv}{J_{\rm vir}}

\newcommand{\rmd}{{\rm d}}
\newcommand{\dd}{\text{d}}

\def\aap{A\&A}

\def\apjl{ApJ}

\def\apjs{ApJS}

\begin{document}
\nolinenumbers

\title{Little Red Dots Reside in Low-Mass Dark-Matter Halos}

\author[0000-0001-6115-0633]{Fangzhou Jiang}
\thanks{Corresponding author: \href{mailto:fangzhou.jiang@pku.edu.cn}{fangzhou.jiang@pku.edu.cn}}
%\thanks{Boya Young Fellow}
\affiliation{Kavli Institute for Astronomy and Astrophysics, Peking University, Beijing, 100871, China}
\affiliation{Department of Astronomy, School of Physics, Peking University, 5 Yiheyuan Road, Beijing, 100871, China}
\email{fangzhou.jiang@pku.edu.cn} 

\author[0009-0008-2362-1367]{Zixiang Jia}
\affiliation{Department of Astronomy, School of Physics, Peking University, 5 Yiheyuan Road, Beijing, 100871, China}
\email{jiazixiang@stu.pku.edu.cn}  

\author[0000-0001-6947-5846]{Luis C. Ho}
\affiliation{Kavli Institute for Astronomy and Astrophysics, Peking University, Beijing, 100871, China}
\affiliation{Department of Astronomy, School of Physics, Peking University, 5 Yiheyuan Road, Beijing, 100871, China}
\email{lho.pku@gmail.com}  

\author[0009-0007-4590-6550]{Zihao Wang}
\affiliation{Department of Astronomy, School of Physics, Peking University, 5 Yiheyuan Road, Beijing, 100871, China}
\email{zihaowang25@stu.pku.edu.cn}

\begin{abstract}
We estimate the dark-matter halo masses of Little Red Dots (LRDs) from their compact sizes and inferred stellar masses.
To this end, we develop a simple physical model connecting galaxy sizes and stellar masses to halo properties, in which the gas in Toomre-unstable disk annuli forms stars.
With halo spins and concentrations drawn from cosmological distributions, the model closely reproduces the observed high-redshift size--stellar mass relations and also broadly agrees with the stellar--halo mass relation from hydrodynamical simulations and empirical galaxy--halo models.
We apply the model to a literature compilation of LRDs, inferring stellar masses from UV-derived star formation rates and gas-phase metallicities by inverting the star-forming main sequence and the high-redshift metallicity--mass relation, respectively.
At $5<z<10$, the resulting stellar-mass distributions have medians and 16th--84th percentiles of $\log(\Ms/\Msun)=7.8_{-0.5}^{+0.5}$ and $6.8_{-1.8}^{+0.9}$, respectively, both favoring lower masses than stellar-dominated SED interpretations.
The difference between the two estimates suggests that LRDs may lie slightly above the star-forming main sequence, in light of the fundamental metallicity relation.
Reweighting model realizations that satisfy the LRD compactness criterion of $<0.1\kpc$ to match these distributions yields halo masses of $\log(\Mv/\Msun)=10.1_{-0.4}^{+0.5}$ and $9.2_{-0.75}^{+0.75}$, respectively.
These halo masses fall below those inferred for low-luminosity active galactic nuclei and those typical of galaxy compaction, leaving room for LRD formation scenarios including direct gas collapse and self-interaction-dark-matter halo collapse.
Merger-tree calculations place possible present-day descendants in halos of roughly Milky Way mass or less, raising the possibility that the Galactic nucleus preserves a relic of an early LRD phase.
\end{abstract}

\keywords{Galaxy dark matter halos (1880) ---
	High-redshift galaxies (734) ---
	Galaxy formation (595) ---
	Galaxy radii (617) ---
	Galaxy masses (607) ---
	Scaling relations (2031) ---
	Supermassive black holes (1663)}


\section{Introduction} \label{sec:intro}

Little red dots (LRDs) are compact, optically red sources discovered at high redshift with the James Webb Space Telescope (JWST) \citep{Kokorev24,Kocevski24}, commonly interpreted as accreting supermassive black holes (BHs)\citep{Matthee24,Taylor24} that are unusually massive relative to their host galaxies \citep{Maiolino24,Chen25a}.
The abundance of LRDs and their high BH-to-stellar mass ratios challenge conventional models of BH seeding \citep{Greene24}.
Within standard cosmology, proposed scenarios invoke either the formation of massive BH seeds by direct gas collapse \citep[e.g.,][DCBH]{CenciHabouzit25} or feedback-free starbursts followed by compaction of gas-rich galaxies \citep{Dekel26}.
Alternative scenarios invoke gravothermal collapse of self-interacting dark matter (SIDM) halos \citep[e.g.,][]{Jiang26} or primordial BHs \citep[e.g.,][]{DeLuca26}.

The masses of LRD host halos  could provide a key probe of these scenarios.
Direct gas collapse requires atomic cooling, typically above $10^7$--$10^8\Msun$ at $z\sim10$ \citep{Visbal14}.
Early seeding by SIDM collapse favors pre-reionization halos with $10^{9.5}\Msun$ \citep{Gu26}.
Galaxy compaction events preferentially occur in more massive halos near the characteristic scale of $\sim 10^{11.5}\Msun$ \citep{Lapiner23}.

Host-halo masses can in principle be constrained through clustering, but current estimates remain uncertain and discrepant.
Using cross-correlations with galaxies, \citet{Arita25} inferred host masses of $\Mv\simeq10^{11.5}\Msun$ for low-luminosity active galactic nucleii (including LRDs) at $z=5$--6, whereas \citet{Zhang26} found $\Mv\simeq10^{10}$-$10^{10.2}\Msun$ at $z=5$--7.
Additionally, these estimates generally map clustering bias to halo mass without accounting for assembly bias, which could be substantial for LRD hosts: if LRDs occupy the earliest-forming 10\% of halos, ignoring assembly bias can overestimate their masses by up to 0.5 dex \citep{Wang26}.
These discrepancies and systematic uncertainties motivate independent estimates based on complementary observables and assumptions.

The compactness of LRDs offers a natural constraint on host-halo masses through the galaxy--halo size connection, an approach explored in a simplified form by \citet{PacucciLoeb25} that merits further investigation.
Nearby galaxies follow $\Rhalf\simeq0.015\Rv$ on average \citep{Kravtsov13}.
As an illustrative estimate, for a galaxy-to-halo size ratio of $\sim$ 0.02, an LRD stellar radius below 0.1 kpc implies halo virial radius of $\Rv\la 5 \kpc$, or a halo mass of $\Mv \la 10^{9.2}\Msun$ at $z\simeq 6$. 
A higher ratio at earlier times, as implied in \citet{Somerville18}, would even lower this estimate.

Stellar masses provide an additional route to halo masses through the stellar--halo mass relation, but remain particularly uncertain for LRDs. 
Under stellar-dominated interpretations, stellar-population-synthesis fits to spectral energy distributions (SEDs) yield stellar masses of $\Ms\sim 10^{8.5}$–$10^{10}\Msun$ for large samples \citep[e.g.,][]{Akins25}, reaching even $10^{10}$–$10^{11}\Msun$ for some cases with prominent Balmer breaks \citep{Baggen24}. 
These estimates, however, depend strongly on the decomposition of stellar and accretion-powered emission \citep{Wang24}: dense gas around a BH can mimic Balmer breaks \citep{InayoshiMaiolino25}. 
Spatially resolved analysis and dynamical constraints instead favor substantially less massive stellar hosts:
\citet{Chen25a} place some hosts below $10^{8.5}\Msun$; Gas kinematics constrain A2744-QSO1 to $\Ms<10^{7.3}\Msun$\citep{Juodzbalis26}; while the resolved host of the lensed LRD Best Friend has $\log(\Ms/\Msun)=7.3^{+0.2}_{-0.8}$ \citep{Judez26}.
These contrasting results motivate complementary stellar-mass estimates for large samples to inform halo-mass constraints.

In this Letter, we use the size limit and stellar-mass estimates of LRDs to constrain their host-halo masses through a simple model of galaxy--halo connection.
We model gas disks embedded in high-redshift halos (\se{model}): identify the annuli where gravitational instabilities develop, take the radius of minimum \citet{Toomre64} $Q$ parameter as the characteristic stellar radius, and assume that a fixed fraction of the unstable gas forms stars.
Drawing halo spins and concentrations from cosmological distributions, we test the predicted size--stellar mass relation against observations of high-redshift galaxies (\se{SizeMass}).
We then apply the model to LRDs (\se{HaloMass}).
We infer stellar masses from UV luminosities by attributing the UV continuum to star formation, assuming negligible dust attenuation, and inverting the star-forming main sequence \citep{Clarke26}.
For sources with oxygen-abundance measurements \citep[e.g.,][]{Nikopoulos26}, we obtain a complementary estimate from the high-redshift mass--metallicity relation \citep{Curti24}.
Guided by published size limits \citep[e.g.,][]{Kokorev24,Furtak23,Furtak24,Guia24,Baggen24,Akins25}, we select model galaxies more compact than 0.1 kpc and reweight them to match the stellar-mass distributions.
We use the resulting halo-mass constraints to explore possible LRD descendants (\se{descendants}).

Throughout this study, we define halos as spherical overdensities with a mean enclosed density of $\Delta=200$ times the critical density of the Universe.
We adopt a flat cosmology with $\Omega_m=0.3$, $\Omega_b=0.0465$, $\Omega_\Lambda=0.7$, $\sigma_8=0.8$, $n_s=1$, and $h=0.7$.

%-----------------------------------------------------------------
\section{Model} \label{sec:model}

\begin{figure*}
    \centering
        \includegraphics[width=\textwidth]{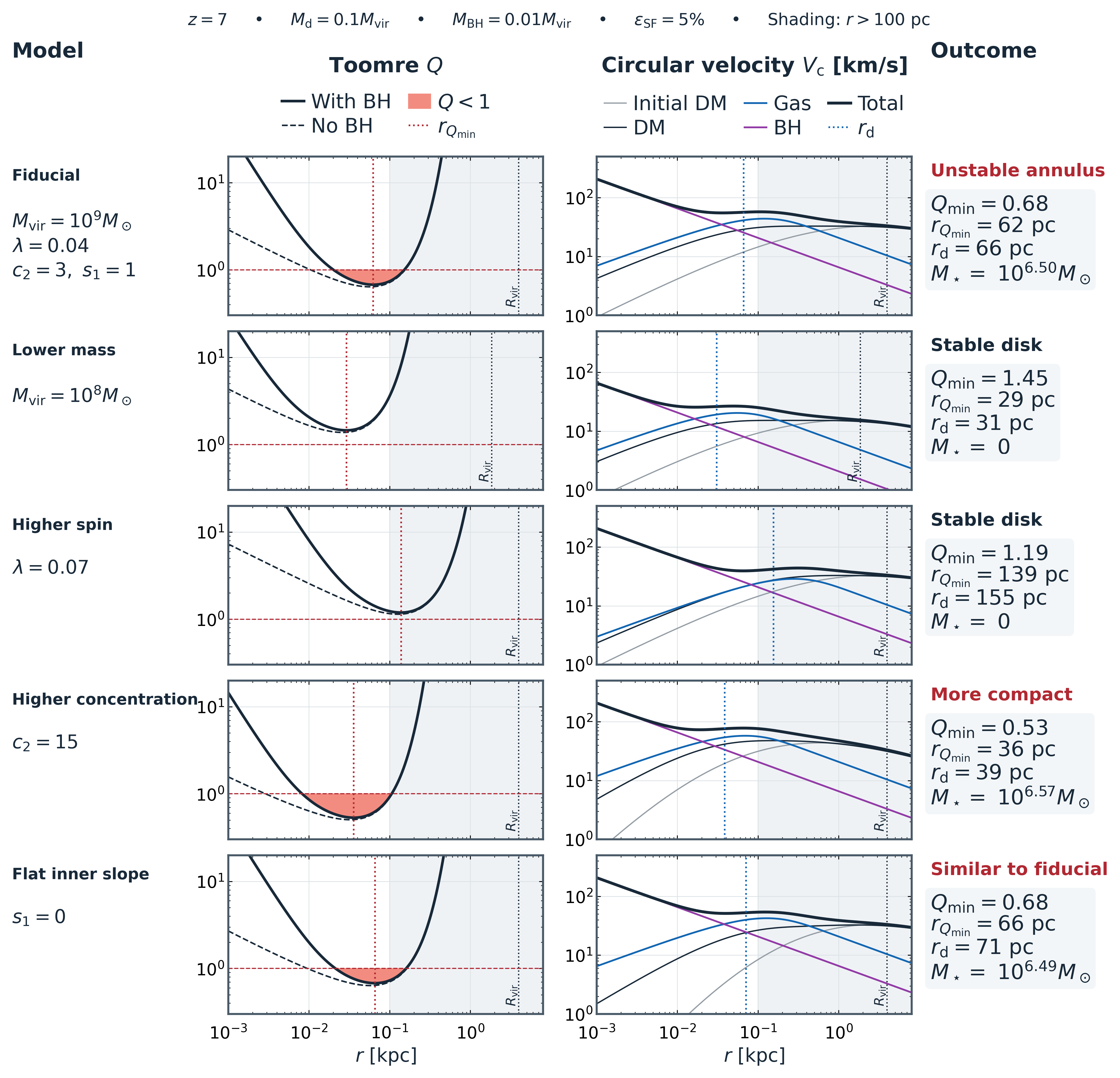}
    \caption{Model illustration: the star-forming regime defined by the Toomre-unstable annulus, and its dependence on halo properties at an early time, $z=7$.
{\it Left}: Toomre $Q$ profiles.
The top row shows the fiducial case: $\Mv=10^9\Msun$, $\lambda=0.04$, $c_2=3$, and $s_1=1$, with gas and BH masses of $0.1\Mv$ and $0.01\Mv$.
Each row below the fiducial case changes one parameter, as indicated.
Solid and dashed $Q$ curves include and omit the BH.
Red shading marks $Q<1$ and the dotted red line marks $\rQmin$.
The gray shading marks $r>100\pc$.
We convert 5\% of the unstable gas into stars, motivated by hydro-simulations results of high-$z$ systems \citep{HorieYajima26}.
{\it Right}: Circular velocities before and after halo contraction, with the gas, BH, and total contributions indicated. 
\quad
Halo mass and spin are the primary factors regulating whether a star-forming annulus exists, while concentration affects its compactness, and the initial inner slope has little effect because adiabatic contraction steepens the central halo profile at the adopted disk mass fraction.
       }
    \label{fig:ToomreQ}
\end{figure*}

We solve for an exponential gas disk in a spherical halo following \citet[][hereafter MMW]{MMW98} , identify its Safronov--Toomre-unstable annulus as the star-formation regime \citep{Safronov60,Toomre64}, and  estimate the stellar mass using an assumed gas-to-star conversion efficiency.
In \se{ToomreRing} and \se{SFthreshold}, we examine how halo properties shape the unstable annulus and use the redshift-dependent threshold for disk instability to delineate the compact LRD-like regime.
In \se{MonteCarlo}, we describe our Monte Carlo sampling procedure for predicting the size--stellar mass and stellar--halo mass relations.
Readers familiar with MMW and disk stability may skip to \Figs{ToomreQ}-\ref{fig:SFthreshold} and the results starting in \se{SizeMass}.

%------------
\subsection{MMW model \& Safronov--Toomre ring}\label{sec:ToomreRing}

We identify gravitationally unstable regions using the criterion,
\be
Q(r)= \frac{\kappa\sigma}{\pi G \Sigma} < 1,
\ee
where $\sigma$ is the effective radial gas velocity dispersion, $\Sigma(r)$ is the gas surface density, and $\kappa(r)$ is the epicyclic frequency,
$\kappa^2=2\Omega^2(1+\rmd\ln\Vc/\rmd\ln r)$, with $\Vc(r)$ the total circular velocity and $\Omega=\Vc/r$ the angular speed.

We adopt an exponential gas disk,
\be\label{eq:DiskProfile}
\Sigma(r) = \frac{\Md}{2\pi\rd^2}e^{-r/\rd},
\ee 
where $\Md$ and $\rd$ are the disk mass and scale radius, respectively.
We adopt a velocity dispersion of $\sigma=10\kms$, which is comparable to the sound speed of atomically cooled gas at $\sim10^4$ K \citep[e.g.,][]{EastwoodKhochfar18}, and is also a typical value for H\,{\sc i} dispersions observed in nearby disk and dwarf galaxies \citep{Tamburro09,Stilp13}.

The host potential regulates the disk extent and influences its stability through $\Vc$ and $\kappa$.
We characterize the halo by its mass $\Mv$, spin $\lambda$, concentration $c_2$, and inner density slope $s_1$.
The Peebles spin parameter \citep{Peebles69},
$\lambda=\Jv|E|^{1/2}/(G\Mv^{5/2})$,
relates the halo angular momentum $\Jv$ to its total energy $E$.
For a virialized halo, the energy can be expressed as
$E=-\fc G\Mv^2/(2\Rv)$, with
\be\label{eq:fc}
\fc=\frac{4\pi\Rv}{\Mv^2}
\int_0^{\Rv}\rho(r)M(<r)r\,\dd r.
\ee
The dimensionless factor $\fc$ encapsulates the dependence on halo structure.
We adopt the Dekel--Zhao density profile \citep{Freundlich20}, which allows an adjustable inner slope and an analytic enclosed-mass profile (see \app{HaloProfile}).
We define $c_2\equiv\Rv/r_2$, where the logarithmic density slope
$s\equiv-\rmd\ln\rho/\rmd\ln r$
equals 2 at $r_2$, and evaluate the inner slope at $s_1\equiv s(0.01\Rv)$.

The disk mass is a fraction $\md$ of the halo mass: $\Md=\md\Mv$.
Since efficient cold-gas accretion can supply substantial gas reservoirs to high-redshift galaxies \citep{Keres05}, we adopt a gas-rich fiducial configuration with $\md=0.1$, placing approximately 65 per cent of the cosmic baryon allotment in the initial disk.
This choice is representative of the gas-rich disks considered in analytical models of high-redshift galaxies \citep[e.g.,][]{Burkert10,DekelSariCeverino09}.
Following the standard angular-momentum-conserving picture of disk formation \citep{FallEfstathiou80,MMW98}, we assume that the disk-forming gas initially shares the halo's specific angular momentum and conserves it during cooling and settling.
Thus, $\Jd/\Md=\Jv/\Mv$, or $\jd=\md=0.1$, where the disk angular momentum is expressed as $\Jd\equiv\jd\Jv$.

Equating $\jd\Jv$ to the disk angular momentum, defined by
$\Jd=\int \Vc(r)\,r\,\Sigma(r)\,2\pi r\,\dd r$,
gives an implicit equation for the disk scale radius:
\be\label{eq:DiskSize}
\rd=\sqrt{2}\,\frac{\jd}{\md}\lambda\Rv\fc^{-1/2}I(\rd)^{-1},
\ee
where
\be\label{eq:Ird}
I(\rd)\equiv\int_0^\infty
\frac{\Vc(\rd u)}{\Vv}u^2e^{-u}\,\dd u,
\ee
with $\Vv$ the virial circular velocity, and $u\equiv r/\rd$.
We include the halo's adiabatic response to disk formation \citep{Blumenthal86} using the prescription of \citet{Gnedin04}, and solve for $\rd$ iteratively (see \app{MMW}).
We also optionally consider a central BH of mass $\Mbh$, whose point-mass contribution enters $\Vc^2$ as $G\Mbh/r$ and thus modifies the frequency $\kappa$ in $Q$.

\Fig{ToomreQ} illustrates the model and its main parameter dependencies.
The fiducial halo in \Fig{ToomreQ} is a $2.3\sigma$ density peak at $z=7$ with $\Mv=10^9\Msun$, $\lambda=0.04$, $c_2=3$, and $s_1=1$.
That is, the spin and concentration are representative of cosmological-simulation results \citep{Bullock01,Yung24}, while the inner slope is approximately NFW-like \citep{NFW97}.
We compare configurations with and without a central BH of mass $\Mbh=0.01\Mv$.
With the MMW calculation of the disk-halo system, we obtain a disk scale radius of $\rd\approx 66$ pc, with the unstable annulus spanning $r\approx20$--150 pc and minimum $Q$ at $\rQmin\approx62$ pc.
We adopt the minimum-$Q$ radius as the characteristic stellar radius, $\Rs$, and use it as our measure of galaxy size in \se{SizeMass}.
We estimate stellar masses as
\be\label{eq:SF}
\Ms = \epsSF \int_{Q(r)<1} \Sigma(r) 2\pi r \rmd r.
\ee
For an integrated star-formation efficiency of $\epsSF=0.05$, the fiducial annulus forms $\Ms\simeq10^{6.5}\Msun$ of stars. 
This integrated fraction consistent with disk-scale values found in high-redshift simulations \citep{HorieYajima26}, and should be distinguished from the star-formation efficiency per free-fall time.

A $10^7\Msun$ BH doubles the inner boundary of the unstable annulus but increases the stellar radius $\Rs$ by 10\% and lowers stellar mass $\Ms$ by 6\%. 
This reflects the well-known effect of a central cusp stabilizing the disk \citep{EastwoodKhochfar18}, much as a stellar spheroid does in morphological quenching \citep{Martig09}.

Lowering $\Mv$ to $10^8\Msun$ or raising $\lambda$ to 0.07 eliminates the unstable annulus. 
Higher spin expands the disk and lowers its surface density. 
Increasing $c_2$ to 15, as favored for the SIDM scenario for LRD formation \citep{Jiang26}, nearly halves $\rQmin$ and confines the annulus within 100 pc. 
The initial inner slope, however, has marginal influence because adiabatic contraction is strong for the high $\md$ adopted here, which steepens the central profile even if it is initially shallow.

%------------
\subsection{Halo mass threshold for star formation, and LRD regime in the halo mass--redshift space}\label{sec:SFthreshold}

 \begin{figure}
    \centering
        \includegraphics[width=\linewidth]{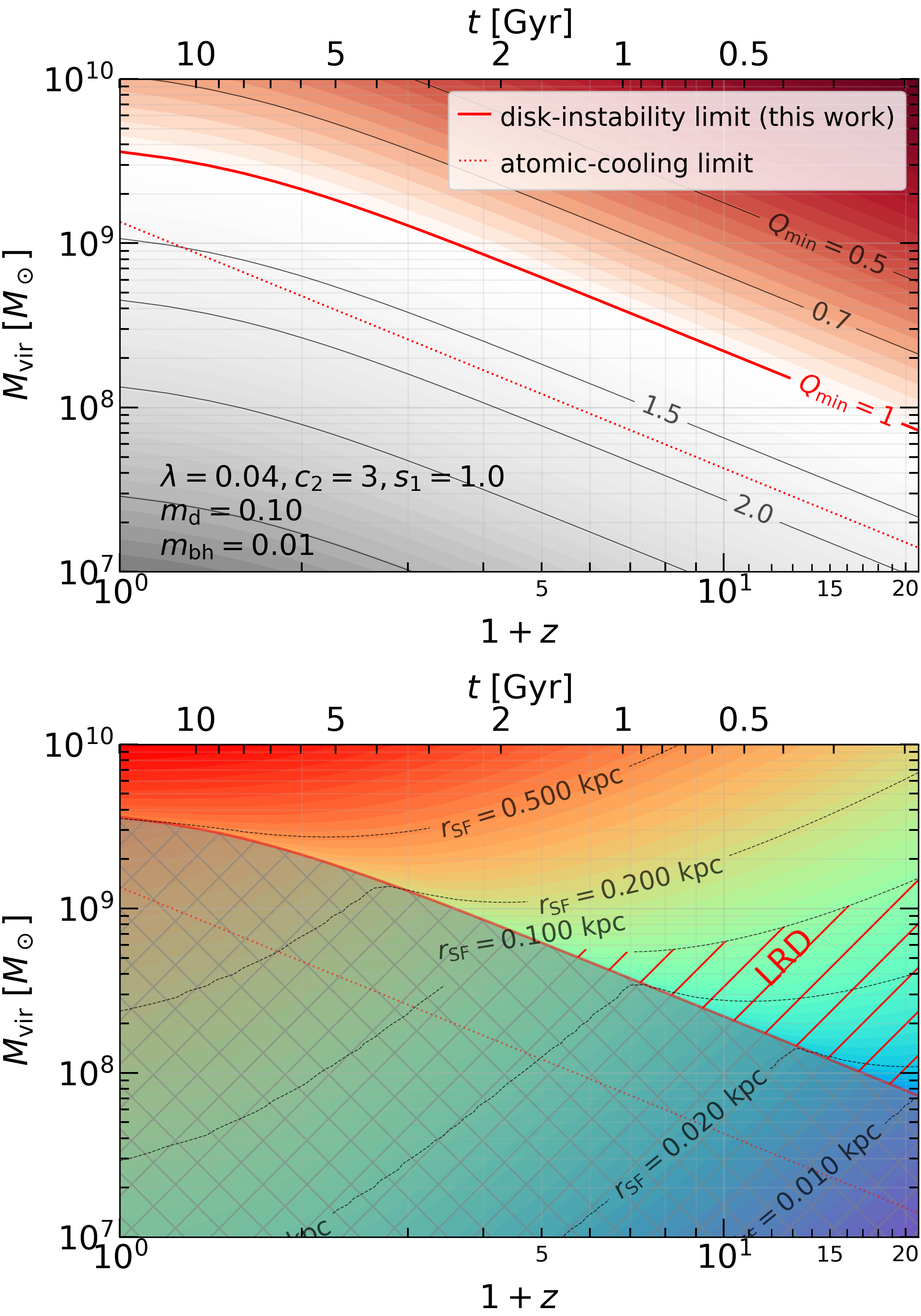}
    \caption{
   Halo mass threshold for disk instability (upper panel) and the compact, LRD regime (lower panel) in the halo mass--redshift space.
   {\it Upper}: Contour of the minimum Toomre parameter, $\Qmin$, for the fiducial model.
   The solid red curve marks $\Qmin=1$, above which the gas disk becomes gravitationally unstable. 
   The dotted red curve indicates the atomic-cooling limit, corresponding to a halo virial temperature of $\sim10^4$ K, above which primordial gas can cool efficiently through atomic hydrogen transitions \citep[e.g.,][]{Chan24}.
   {\it Lower}: Contours of the star-formation range, $\rSF$, defined as the outer $Q(r)=1$ crossing (For stable disks, as in the grey hatched region, the minimum-$Q$ radius is used as a placeholder).
   The red-hatched region satisfies both $\rSF<0.1\kpc$ and $\Qmin<1$, identifying compact, star-forming systems that are LRD-like.
          }
    \label{fig:SFthreshold}
\end{figure}

We evaluate the model across the halo mass--redshift plane to identify a redshift-dependent threshold for disk instability and star formation.
The upper panel of \Fig{SFthreshold} shows contours of the minimum $Q$ parameter, $\Qmin$, for our fiducial parameters ($\lambda=0.04$, $c_2=3$,  $s_1=1$, $\md=0.1$, and $\mbh\equiv\Mbh/\Mv=0.01$).
For these representative halo structures, the $\Qmin=1$ contour defines a threshold above which the disk becomes gravitationally unstable, rising from $\Mv\simeq10^{8.3}\Msun$ at $z=10$ to $10^9\Msun$ at $z\simeq2.5$.
For comparison, the atomic-cooling limit corresponds to a halo virial temperature of $\sim10^4$ K, above which collisional excitation of neutral hydrogen enables efficient radiative cooling of primordial gas.
Since the virial temperature scales as $T_{\rm vir}\propto\Mv^{2/3}(1+z)$ during the matter-dominated era, the halo mass threshold for cooling is \citep[e.g.,][]{Chan24},
\be\label{eq:AtomicCoolingLimit}
M_{\rm thres}\sim5\times10^7\Msun \left(\frac{1+z}{9}\right)^{-3/2}.
\ee
The instability threshold scales similarly with redshift but lies about five times higher for our fiducial parameters.

The normalization of the instability threshold depends on halo structure (while the redshift trend is preserved).
At $\lambda=0.015$, representative of the low-spin halos proposed as LRD hosts by \citet{PacucciLoeb25}, the instability threshold is approximately 0.45 times the atomic-cooling limit.
For most halos, however, disk instability imposes a more stringent limit for star formation.
A similar stability argument has been invoked to explain gas-rich dark galaxies \citep{Verde02}.

The lower panel of \Fig{SFthreshold} shows contours of the outermost star-formation radius ($\rSF$), defined as the outer crossing of $Q(r)=1$. 
We adopt compactness and ongoing star formation as joint criteria for an {\it LRD-like} system, motivated by the compact emission and evidence for young stellar populations in observed LRD hosts \citep[e.g.,][]{Asada26,Judez26}.
These criteria correspond to $\rSF<0.1\kpc$ and $\Qmin<1$ here, defining the red-hatched, wedge-shaped region.
For the representative halo structures adopted here, the LRD-like regime lies at $z\ga4$, remarkably consistent with the observed rapid decline in LRD counts below $z\sim4.5$ \citep{Kocevski24}.
At low spin the compact unstable region extends to $z=0$, but atomic cooling restricts it to $z>1$ (\app{LowSpinSFthreshold}).

%------------
\subsection{Monte Carlo model realizations}\label{sec:MonteCarlo}

\begin{figure*}
    \centering
        \includegraphics[width=\textwidth]{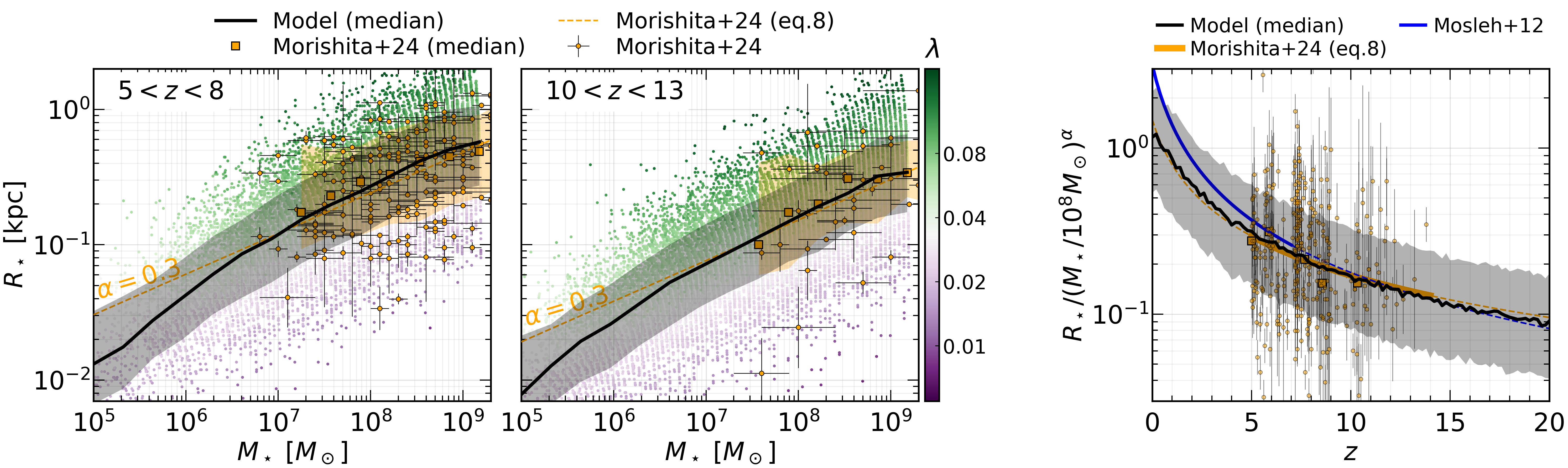}
    \caption{Model size--stellar mass relation compared with observations.
    {\it Left panels}: model realizations and the \citet{Morishita24} galaxy sample in two redshift intervals.
    Color indicates halo spin.
    Orange circles and squares show measurements and binned medians. 
    Black curves show model medians. 
    Shading encloses the 16th--84th percentiles. 
    The dashed orange line approximately describes both the observed and model median relations using \eq{SizeMassRelation}, with slope $\alpha=0.3$.
    {\it Right}: redshift evolution of the mass-normalized sizes,
    $\Rs/(\Ms/10^8\Msun)^{\alpha}$.
    Orange curves show our approximation (\eq{SizeMassRelation}). 
    Blue curve shows the \citet{Mosleh12} fit. 
    Dashed extensions in the right panel are extrapolations.
    }
    \label{fig:SizeMass}
\end{figure*}

To predict galaxy size--stellar mass relations and to check the model against high-$z$ observations, we consider Monte Carlo realizations of dark-matter halos. 
At each redshift on a uniform grid spanning $0\le z\le20$ with spacing $\Delta z=0.2$, we sample halo masses uniformly in logarithmic space over $6.5\le\log(\Mv/\Msun)\le11.5$, in steps of 0.05 dex.
At each grid point we draw 20 pairs of halo spins and concentrations. 
Following \citet{MMW98}, we draw spin from a log-normal distribution with median $\lambda=0.05$ and dispersion $\sigma_{\ln\lambda}=0.5$. 
\footnote{More recent cosmological simulations yield typical Peebles spin parameters of $\lambda\simeq0.04$ \citep[e.g.,][]{ZjupaSpringel17}, slightly below the MMW median and motivating our choice for the case studies in \se{SFthreshold}.}
Following \citet{Jiang26}, we draw concentrations from a log-normal distribution with median $c_2 = 2.8$ and dispersion $\sigma_{\log c_2} = 0.19$, based on the {\tt VVV} simulations \citep{Wang20}.
At $z\ga5$, the concentration distribution is nearly independent of halo mass and redshift, as also found in the {\tt GUREFT} simulations \citep{Yung24}. 
For unstable disks we record $\Rs=\rQmin$ and $\Ms$ from \eq{SF} with $\epsSF=0.05$. Our prior is uniform in $\log\Mv$ because the LRD selection function is uncertain. 
Weighting by halo abundance would favor lower masses.

%-----------------------------------------------------------------
\section{Model evaluation: galaxy size--mass relation} \label{sec:SizeMass}

We test the model against the high-redshift galaxy sample at $5<z<14$ compiled by \citet{Morishita24} from nine JWST fields. 
Their PSF-corrected major-axis effective radii come from exponential fits at rest-frame $1600$ \AA. 
These UV sizes trace recent star formation and approximate $\rQmin$. 
The sample requires UV detection and successful fits and is incomplete in stellar mass.

The left panels of \Fig{SizeMass} show the size--mass relations at $5<z<8$ and $10<z<13$.
The model predictions agree closely with the observations in both the median trend and the scatter at fixed stellar mass.
We describe the relation using a widely-used power-law mass dependence and a redshift-dependent normalization \citep[e.g.,][]{vanderWel14}
\be\label{eq:SizeMassRelation}
\frac{\Rs}{\kpc} \simeq 10^{\beta_z} (1+z)^{\alpha_z} \left(\frac{\Ms}{10^{8}\Msun}\right)^{\alpha}.
\ee
A slope of $\alpha\simeq0.3$, together with $\beta_z=0.17$ and $\alpha_z=-0.9$, approximately describes well both the observed and model median trends.\footnote{\citet{Morishita24} actually report $\alpha\simeq0.2$, $\beta_z=-0.21$, and $\alpha_z=-0.44$. Our adopted parameterization also provides a reasonable description of the plotted data, with a redshift dependence closer to that of \citet{Mosleh12}. We use it as an illustrative description rather than a formal best fit.} 

The right panel of \Fig{SizeMass} compares the redshift evolution of the mass-normalized size, 
$\Rs/(\Ms/10^{8}\Msun)^{\alpha}$. 
The model predictions again agree closely with the \citeauthor{Morishita24} result, but follow a shallower redshift trend than the \citet{Mosleh12} observational fit ($\alpha_z = -1.2$ and $\beta_z = 0.5$). 
Lowering $\epsSF$ from 0.05 to 0.01 at late times would raise the normalized size by $5^{0.3}\simeq 2$, reducing the discrepancy. 

Therefore, despite its simplicity, the model likely captures key aspects of high-$z$ star formation and implies that star formation at early times may occur in disky configurations. 
Its success in reproducing the observed size--mass relation provides a basis for applying it to LRDs to infer their host-halo masses (\se{HaloMass}).

%-----------------------------------------------------------------
\section{Halo masses of LRDs}\label{sec:HaloMass}

\begin{figure*}
    \centering
        \includegraphics[width=\textwidth]{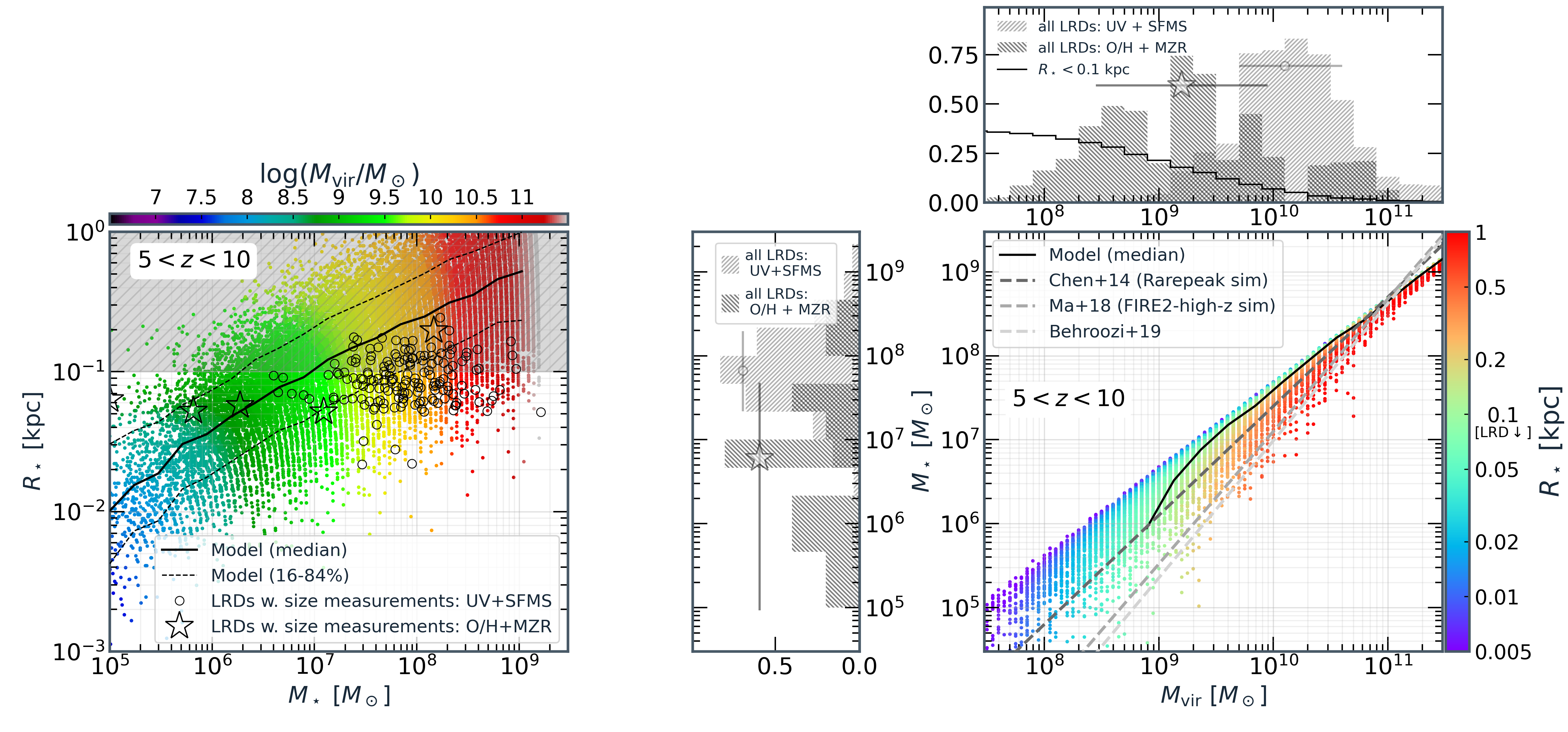}
    \caption{
    LRD host-halo mass estimates at $5<z<10$.
    {\it Left}: size--stellar mass relation of the model realizations, colored by halo mass, compared with a subset of the LRDs in our compilation with size measurements.
 Circles and stars indicate stellar masses inferred by inverting the star-forming main sequence using UV-based SFRs (UV+SFMS) and the mass--metallicity relation using oxygen abundances (O/H+MZR), respectively.
    {\it Right}: stellar--halo mass relation of the model realizations, colored by size, compared with simulation results \citep{Chen14,Ma18} and the empirical \texttt{UniverseMachine} relation \citep{Behroozi19}.
     The side histograms show stellar masses. 
     The top histograms show halo masses after weighting compact models to match each distribution, with the unweighted compact sample in black. Symbols and bars mark medians and 16th--84th percentiles.
    Symbols and bars mark the medians and 16th--84th percentile intervals.
              }
    \label{fig:HaloMass}
\end{figure*}

%-------------
\subsection{Stellar mass inference}\label{sec:StellarMass}

Our compilation includes 554 LRDs with UV absolute magnitudes \citep{Labbe23,Kokorev24,Kocevski24,deGraaff26,Pan26,Kageura26,Tang26} and 29 with oxygen-abundance measurements or limits \citep{Nikopoulos26,Ivey26,Papovich26,Tang26}.
The compilation is not statistically complete.

For objects with UV magnitudes, $\MUV$, we convert UV absolute magnitudes $\MUV$ to star formation rates (SFRs) using the 1600~\AA\ calibration of \citet{Clarke26},
\be\label{eq:SFR}
\frac{\rm SFR}{\Msun \yr^{-1}} = 6.50\times10^{-29}\left(\frac{\LUV}{\erg \s^{-1} \Hz^{-1}}\right),
\ee
where
\be
\LUV = 10^{0.4(51.6-\MUV)}
\erg \s^{-1} \Hz^{-1}.
\ee
We then infer stellar masses by inverting the star-forming main sequence (SFMS), based on recent SFMS measurements from JADES and AURORA \citep{Clarke26}. 
At a pivot stellar mass of $10^{9.11}\Msun$, \citeauthor{Clarke26} find that the UV-based specific SFR evolves as ${\rm sSFR}\propto(1+z)^{1.36}$.
Motivated by the weak redshift dependence of the SFMS slope $\alpha$ as in ${\rm SFR}\propto \Ms^\alpha$, we adopt their highest-redshift measurement, $\alpha=0.79$, at $6<z<7$, and normalize the relation to their measured SFR of $10^{0.91}\Msun\yr^{-1}$ at the pivot mass, taking $z=6.5$.
This yields a SFMS with continuous redshift input:
\be\label{eq:StellarMassFromSFMS}
\log\left(\frac{\Ms}{\Msun}\right)=\frac{\log\left(\frac{\rm SFR}{\Msun\yr^{-1}}\right)+7.477-1.36\log(1+z)}{0.79}.
\ee
We extrapolate this relation below $10^{8.5}\Msun$ and above $z=7$.
We have separately verified that adopting the widely used SFMS of \citet{Speagle14}, together with their corresponding UV-to-SFR calibration of \citet{KE12} (i.e., with $8.4\times10^{-29}$ in \eq{SFR}) yields nearly identical results,
with a median absolute difference of 0.06 dex in the inferred stellar masses at $5<z<10$. 

Admittedly, this approach involves several assumptions.
First, we attribute all UV to star formation. 
Any contribution from the active galactic nucleus or its surrounding gas would reduce the stellar UV luminosity and hence the inferred SFR \citep{deGraaff26,Ando26}.
Because the SFMS has SFR increasing monotonically with stellar mass, our estimates are upper limits with respect to nonstellar UV contamination.
Second, we assume negligible attenuation of the UV-emitting component, motivated by the blue UV continua and evidence that their red optical spectra do not necessarily reflect dust reddening \citep{Kokorev24,Setton25,Naidu25}.
This assumption does not require the entire system to be dust-free \citep{Delvecchio25}.
Finally, main-sequence membership itself remains uncertain.
Given all these uncertainties, it is perhaps fair to say that our estimates provide a complementary, assumption-dependent check of SED-based masses, which are themselves uncertain and sensitive to the decomposition of stellar and nonstellar emission.  

For objects with gas-phase oxygen abundances, $Z \equiv 12+\log({\rm O}/{\rm H})$, we infer stellar masses by inverting the high-redshift JADES mass--metallicity relation (MZR) derived by \citet{Curti24}:
\be\label{eq:MZR}
\log\left(\frac{\Ms}{\Msun}\right) = 8 + \frac{Z-Z_{m8}(z)}{\beta(z)},
\ee
where $Z_{m8}(z)$ is the oxygen abundance at $\Ms=10^{8}\Msun$, and $\beta(z)$ is the logarithmic slope. 
\citeauthor{Curti24} report $Z_{m8} = 7.75$ and $\beta(z) = 0.18$ for $3\leq z<6$, and $Z_{m8} = 7.65$ and $\beta(z) = 0.11$ for $6\leq z<10$. 
Applying these relations assumes that the measured abundances trace host-galaxy gas and that the hosts follow the adopted MZR.

We also collect published size estimates and limits, mainly from \citet{Kokorev24} and \citet{Akins25}, supplemented by individual studies \citep{Naidu25,Taylor25,Ivey26}.
Most reported sizes are effective radii inferred from PSF-convolved S\'ersic fits to JWST/NIRCam F444W images.
Of the UV-selected sources, 251 have size information, including 8 with oxygen-abundance measurements.
We use this subset to compare the LRDs with the model realizations in size--mass plane.\footnote{F444W probes rest-frame optical light at $5<z<10$. UV and optical sizes are similar on average for ordinary galaxies \citep{Morishita24}, but LRDs can be more extended in the UV \citep{Cloonan26}.The comparison with our star-formation radius is therefore approximate.}
The availability of size constraints may favor brighter or intrinsically more extended sources, because forward modeling can constrain intrinsic radii below the PSF width when the signal-to-noise ratio and PSF characterization are sufficient. 

The left panel of \Fig{HaloMass} compares the LRDs and our model realizations in the size--stellar mass plane at $5< z <10$.  
At their UV-inferred masses, many LRDs lie below the median model size by roughly the model scatter.
The lower metallicity-based masses move them closer to the median. 
Compact models overlapping the data mostly inhabit halos with $\Mv\la10^{10.5}\Msun$.

A natural question is whether LRD hosts constitute an unusual population of high-redshift galaxies in terms of their halo properties and thus, related, their star-formation radii and stellar masses.
For example, the SIDM scenario preferentially selects early-forming halos with high concentrations \citep{Jiang26,Wang26,Gu26}.
Such unusual halo properties, however, need not translate into equally unusual galaxy properties.
As illustrated in \Fig{ToomreQ}, a fivefold increase in halo concentration reduces the characteristic stellar radius by only a factor of two while leaving the stellar mass roughly unchanged.
Although LRDs preferentially occupy the compact side of the size--mass relation, their inferred stellar masses and measured sizes overlap substantially with the distribution predicted for the general galaxy population (\Fig{HaloMass} {\it Left}).
By imposing the compactness constraint in our halo-mass inference below, we thus implicitly account, at least in part, for the possibility that LRDs preferentially inhabit halos with atypical structural properties.

The right panels of \Fig{HaloMass} include sources without size measurements.
As shown in the main panel, our stellar--halo mass relation broadly agrees with results from the \texttt{FIRE-2} high-redshift simulations \citep{Ma18}, the pre-reionization \texttt{Rarepeak} simulation \citep{Chen14}, and \texttt{UniverseMachine} \citep{Behroozi19}.
For the latter, we use the best-fit relation for all galaxies, excluding the stellar halo, evaluated at $z=7.5$.
The model predicts somewhat higher $\Ms/\Mv$ ratios and a shallower slope over part of the mass range, potentially reflecting the omission of feedback and the constant integrated star-formation efficiency adopted here.
Given the uncertainties and extrapolations involved in the reference relations, we do not interpret these differences further.

The side panel on the right side of \Fig{HaloMass} shows the inferred stellar-mass distributions. 
Their medians and 16th--84th percentile intervals are $\log(\Ms/\Msun)=6.8_{-1.8}^{+0.9}$ for the metallicity-based estimates and $7.8_{-0.5}^{+0.5}$ for the UV-based estimates.
Although their medians differ by approximately 1 dex, the distributions overlap, and both favor lower masses than stellar-dominated SED interpretations \citep[e.g.,][]{Akins25,Baggen24}.

Substantially higher masses than inferred here would place hosts below {\it both} the SFMS (SFR $\propto \Ms^\alpha$) and MZR ($Z\propto\Ms^\beta$).
However, such simultaneous offsets are at odds with the fundamental metallicity relation, in which higher-SFR galaxies have lower metallicities at fixed stellar mass \citep{Mannucci10}.
Conversely, placing LRDs above the SFMS would lower their UV-inferred masses, while the associated downward shift in the MZR would raise the metallicity-inferred masses, narrowing the gap!
Hence, we speculate that the LRDs, particularly the most metal-poor sources, may lie slightly above the star-forming main sequence.

The relatively low stellar masses inferred here are consistent with the elevated BH-to-stellar mass ratios
reported for LRDs \citep[e.g.,][]{Furtak24,Chen25a,PerezGonzalez26,Boonmee26} -- see \citet{InayoshiHo26} for a review.
For illustration, a BH mass of $\Mbh=10^6\Msun$ corresponds to $\Mbh/\Ms\simeq1:63$ and $1:6.3$ at the UV- and metallicity-based median stellar masses, respectively.

%-------------
\subsection{Halo mass inference}\label{sec:HaloMass}

For halo-mass inference, we impose $\Rs=\rQmin<0.1\kpc$, a less restrictive size cut than requiring the entire unstable annulus to lie within 100 pc (\Fig{SFthreshold}). 
We re-weight the Monte Carlo model realizations to reproduce the inferred stellar-mass distributions.
We treat the UV-based and metallicity-based stellar-mass distributions separately.

In equal bins over $5\le\log(\Ms/\Msun)\le10$, let $P_j$ be the observed probability and $N_j$ the number of models with $\Rs<0.1\kpc$. Each such model in bin $j$ receives weight
\be\label{eq:weight}
w_i=\frac{P_j}{N_j\,C},
\qquad
{\rm where \,\,\,} C\equiv\sum_{j:N_j>0}P_j,
\ee
while other models receive zero weight. The factor $C$ normalizes the weights over populated bins. We use nominal stellar masses without propagating measurement errors or intrinsic scatter into the weights.

As shown in the upper-right panel of \Fig{HaloMass}, the inferred halo-mass distributions have medians and 16th--84th percentile intervals of $\log(\Mv/\Msun)=9.2_{-0.75}^{+0.75}$ for the metallicity-based stellar masses, and $\log(\Mv/\Msun)=10.1_{-0.4}^{+0.5}$ for the UV-based stellar masses. 
The halo-mass distributions overlap, and their medians lie below those inferred from the clustering of low-luminosity active galactic nuclei by \citet{Arita25} and those associated with the compaction scenario discussed by \citet{Dekel26}.
The UV-based estimate broadly agrees with the LRD clustering results of \citet{Zhang26}.
The metallicity-based estimate favors low-mass hosts relevant to timely gravothermal collapse in the SIDM scenario \citep{Jiang26,Wang26,Gu26}.
 
For comparison, selecting realizations solely by compactness ($\Rs<0.1\kpc$) produces a halo-mass distribution weighted toward $\Mv\la10^8\Msun$.
That is, adding the inferred stellar-mass distributions shifts the characteristic halo masses upward.
Compactness alone therefore permits lower-mass hosts and raises the possibility of a fainter LRD population with weaker stellar emission.

%-----------------------------------------------------------------
\section{Discussion: descendants of LRDs} \label{sec:descendants}

\begin{figure*}
    \centering
        \includegraphics[width=0.87\textwidth]{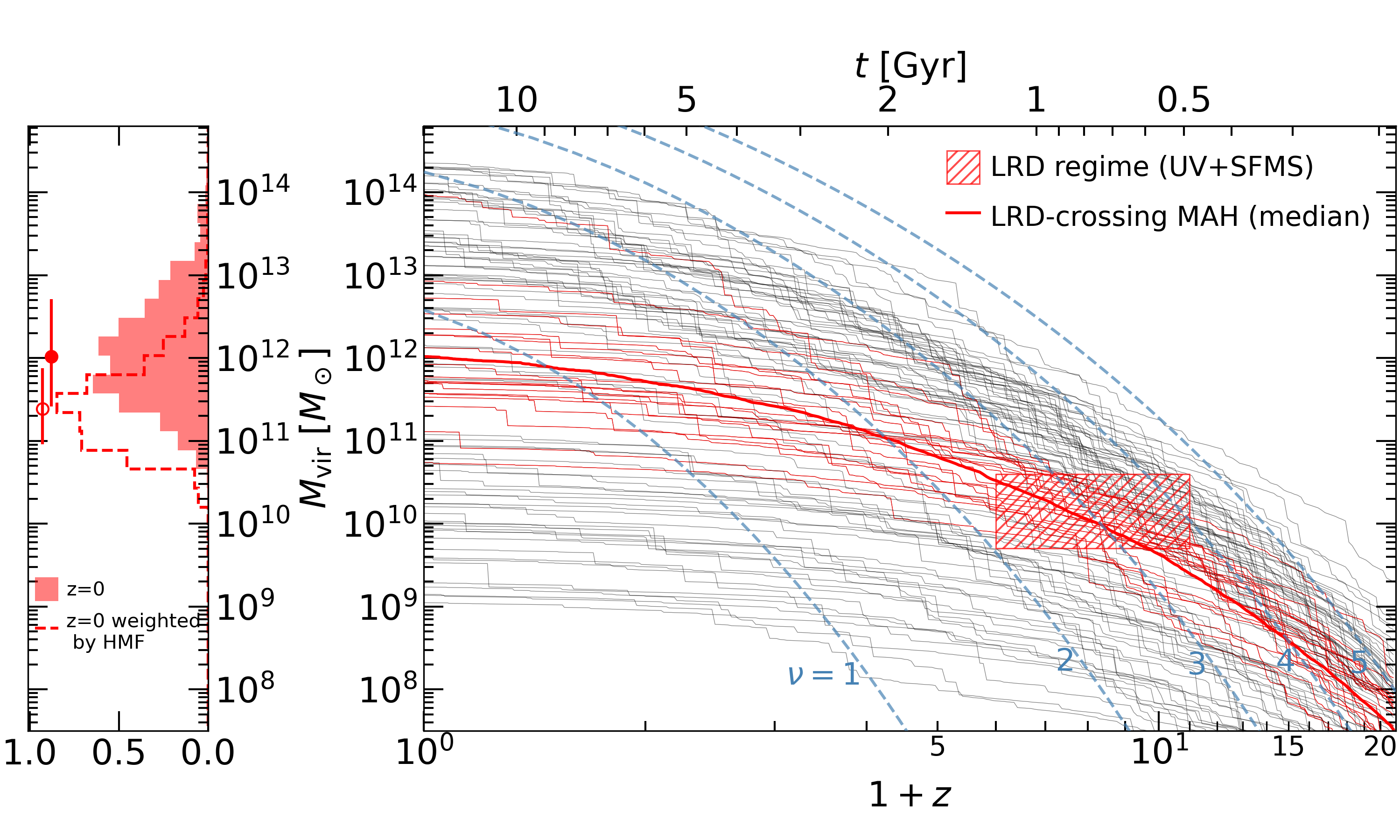}
    \caption{
    Possible descendants of the LRDs.
    Thin gray curves trace the main progenitors mass histories of Monte Carlo merger trees (sampled uniformly in present-day logarithmic halo mass).
    The red-hatched box marks the UV-inferred LRD regime, $5<z<10$ and $9.7<\log_{10}(\Mv/\Msun)<10.6$.
    Histories spending more than one cosmic dynamical time (evaluated at $z=5$) within this region are highlighted in red and marked as LRD descendants. 
    The thick red curve shows their LRD-crossing-time weighted median.
    Blue dashed curves indicate contours of peak heights.
    The side panel shows the descendant halo-mass distributions at $z=0$, with and without additional halo-mass-function (HMF) weighting, as indicated.
    Solid and open circles with bars mark the corresponding medians and 16th--84th percentile intervals.
    \quad
    The LRD regime corresponds to $\sim 3\sigma$ density peaks, and the descendant mass distributions peaks around the Milky-Way mass, raising the possibility that the Galactic nucleus preserves an LRD remnant (see text in \se{descendants}). 
    }
    \label{fig:descendants}
\end{figure*}

To explore possible descendants of the LRDs, we identify halo mass assembly histories (MAHs) that pass through the LRDs' inferred host-halo mass range at high $z$.
We generate extended Press--Schechter merger trees \citep{LC93,PCH08} with \SatGen\ \citep{Jiang21}, sampling present-day halos uniformly in $\log(\Mv/\Msun)$ from 9 to 14.5.
The mass histories of their most-massive progenitors are shown as thin curves in \Fig{descendants}.

For this proof-of-concept calculation, we only use the UV-based LRD regime:
$5<z<10$ and $9.7<\log_{10}(\Mv/\Msun)<10.6$, indicated by the red-hatched box in \Fig{descendants}. 
For each halo $i$, we measure the cosmic time spent within this region, $\tau_i$.
We classify a halo's history as {\it LRD-crossing} if $\tau_i$ exceeds one cosmic dynamical time (evaluated at $z=5$, approximately $0.2\Gyr$).
We then weight the selected histories by the time spent in the LRD regime,
\be
w_i=\frac{\tau_i}{\sum_{j\in\mathcal{S}}\tau_j},
\ee
where $\mathcal{S}$ denotes the LRD-crossing sample.
Longer passages therefore receive greater weight.
This practice of weighting by time in the LRD regime makes the inferred descendant masses less sensitive to the exact boundaries of the LRD regime (compared to selecting every halo whose MAH enters the LRD regime regardless of duration).
We also verified that requiring LRD-crossing durations of one or two dynamical times has little effect on the median descendant mass.
We use the weighted mass distributions to calculate the median LRD halo mass histories, and to infer descendant halo-mass distributions at lower redshifts.

The descendants have
$\log(\Mv/\Msun)=12.0_{-0.6}^{+0.7}$ at $z=0$ and
$11.4_{-0.5}^{+0.5}$ at $z=2$.
The characteristic present-day mass is therefore close to that of the Milky Way \citep{Cautun20}.
Admittedly, the result depends on the sampling strategy of root halo masses.
To account for their relative abundance, we additionally weight each history by the present-day halo mass function (HMF) using \hmf \citep{Murray13}. 
This shifts the descendant distributions to $\log(\Mv/\Msun)=11.4_{-0.4}^{+0.5}$ at $z=0$, still touching the Milky-Way scale, and $11.0_{-0.4}^{+0.4}$ at $z=2$.
Thus, the inferred descendants span sub-Milky-Way to Milky-Way-scale halos.

This overlap raises the intriguing possibility that our home Galaxy experienced an LRD phase.
Independent evidence suggests relatively early Galactic assembly.
Reconstructions based on its globular-cluster population indicate that the Milky Way had assembled approximately 25 and 50 per cent of its present-day halo mass by $z\simeq3$ and $z\simeq1.5$, respectively \citep{Kruijssen19}, so for a present-day mass near $10^{12}\Msun$, this implies a progenitor mass of a few $10^{11}\Msun$ around $z\sim2$, in agreement with the LRD tracks.
Besides, the Galactic nuclear star cluster (NSC) offers an intriguing possible relic of an LRD phase.
Its present-day stellar mass, $\Ms\simeq10^{7.4}\Msun$, falls within the range inferred here for the LRDs, while its effective radius of $\simeq4.2$ pc comfortably satisfies our compactness criterion of $<100$ pc \citep{Schodel14}.
The Galactic NSC also surrounds a BH of mass $\Mbh\simeq4\times10^6\Msun$ \citep{GRAVITY19}, comparable to those inferred for many LRDs.
The BH-to-nuclear-cluster mass ratio, $\Mbh/\Ms\simeq0.16$, resembles the high ratios of LRDs, assuming marginal BH growth since the LRD epoch.
Moreover, detailed modeling of the stellar populations reveals that a dominant ancient population accounts for approximately 75--80 per cent of the inferred stellar mass that is 13 Gyr old \citep{Schodel20,GallegoCano26}, placing its formation within the LRD epoch.
Together with the overlap between the Milky Way's halo mass and our predicted descendant distribution, these similarities in the stellar mass, BH-to-stellar mass ratio, compactness, and formation epoch make the Galactic nucleus a possible candidate for a relic of an early LRD.

%-----------------------------------------------------------------
\section{Conclusion}\label{sec:conclusion}

In this Letter, we develop a simple physical approach for predicting the characteristic star-formation radii and stellar masses of high-redshift galaxies. 
We combine the disk--halo model of \citet{MMW98} with a Safronov--Toomre instability analysis \citep{Safronov60,Toomre64}, converting a fixed fraction of the gas in unstable annuli into stars.
We characterize how halo structure and central BH mass affect disk stability and the extent of star formation.
For representative halo configurations, the compact, star-forming regime lies at $z\ga4$, broadly consistent with the observed redshift distribution of the LRDs.
  
Drawing halo spins and concentrations from cosmological distributions, and adopting a disk-scale integrated star-formation efficiency of $\epsSF=0.05$ that is in agreement with simulation estimates \citet{HorieYajima26}, we show that the model closely reproduces the observed high-redshift size--stellar mass relation \citep{Morishita24}.
The predicted stellar--halo mass relation also broadly agrees with hydrodynamical simulations \citep{Chen14,Ma18} and the empirical \texttt{UniverseMachine} result \citep{Behroozi19}.
The model reproduces not only the slope and normalization of the observed size--mass relation, but also its scatter and redshift evolution \citep{Mosleh12,Morishita24}.
This agreement, achieved with basically no parameter tuning, suggests that the model have captured important physical ingredients of star formation in early galaxies.
In particular, we speculate that early star formation may occur predominantly through gravitational instability in compact, disky configurations, rather than in transient turbulent, compressive regions generated by interactions between feedback-driven bubbles and infalling filaments.

We apply this framework to constrain the host-halo masses of the LRDs, combining their compactness with stellar masses inferred from galaxy scaling relations.
Our literature compilation contains 554 sources with UV luminosities and 29 with oxygen-abundance measurements or limits.
We infer their stellar masses by converting UV luminosities into SFRs and inverting the SFMS (SFR$\propto \Ms^\alpha$) based on recent JWST measurements \citep{Clarke26}, or by inverting the high-redshift MZR ($Z\propto\Ms^\beta$) \citep{Curti24}.
At $5<z<10$, the resulting stellar-mass distributions have medians and 16th--84th percentile intervals of
$\log_{10}(\Ms/\Msun)=7.8^{+0.5}_{-0.5}$
and $6.8^{+0.9}_{-1.8}$ for the UV-based and metallicity-based estimates, respectively.
Both favor lower masses than stellar-dominated SED interpretations \citep[e.g.,][]{Akins25}, and are consistent with the spatially resolved analyses of \citet{Chen25a}, \citet{Juodzbalis26}, and \citet{Judez26}.
Reconciling both with substantially higher stellar masses would require offsets below both the SFMS and the MZR, and such simultaneous offsets are not naturally expected from the conventional SFR--metallicity dependence at fixed stellar mass \citep{Mannucci10}. 
Interestingly, in light of the fundamental metallicity relation, the $\sim1$ dex difference between these two estimates suggests that LRDs may lie slightly above the star-forming main sequence. 

We select compact model realizations with $\Rs<0.1\kpc$ and re-weight them to reproduce the inferred stellar-mass distributions.
The resulting host-halo masses are $\log(\Mv/\Msun)=10.1^{+0.5}_{-0.4}$ for the UV-based estimates and $9.2^{+0.75}_{-0.75}$ for the metallicity-based estimates.
Compactness alone permits still lower-mass hosts.
These results favor characteristic masses below those inferred for low-luminosity active galactic nucleii \citep{Arita25} and below the halo masses associated with major galaxy compaction \citep{Dekel26}.
They leave room for, and, potentially provide independent constraints, on LRD formation scenarios, including DCBH and SIDM core-collapse.

Finally, we trace possible descendants using Monte Carlo halo merger trees.
Selecting halos whose mass assembly histories remain within the UV-inferred LRD regime for at least one halo dynamical time yield a median descendant mass of $\log(\Mv/\Msun)\simeq12.0$ at $z=0$.
Additional halo-abundance weighting lowers this median to $\simeq11.4$, placing the descendants predominantly in sub-Milky-Way to Milky-Way-scale halos.
The Galactic nucleus thus offers an intriguing possible relic: its nuclear star cluster has a stellar mass comparable to our LRD estimates, is sufficiently compact to satisfy the LRD size criterion, surrounds a BH of comparable mass, and contains a substantial ancient population whose inferred formation epoch overlaps the LRD era.
These similarities motivate the notion of a possible LRD phase in the Milky Way's history.

%-----------------------------------------------------------------

\begin{acknowledgments}
F.J. acknowledges helpful discussions with Kohei Inayoshi, Qinyue Fei, Jinyi Shangguan, and Linhua Jiang. 
F.J. is support by the National Key R\&D Program of China (2025YFA1614103), National Natural Science Foundation of China (12473007), and China Manned Space Program (CMS-CSST-2025-A03). 
LCH acknowledges support by the NSFC (12233001) and the National Key R\&D Program of China (2022YFF0503401).
\end{acknowledgments}

%-----------------------------------------------------------------

\bibliography{LRDhalo}{}
\bibliographystyle{aasjournal}

%-----------------------------------------------------------------

\appendix
\twocolumngrid

%-----------------------------------------------------------------

\section{Halo density profile}\label{app:HaloProfile}

In this work, we used the Dekel-Zhao profile \citep{Freundlich20} to describe the initial dark-matter halo.
This profile offers adjustable inner slope and simple analytical expressions for many dynamical quantities \citep[see, e.g., the appendix of][for details]{Jiang21}. 
Its density profile is given by
\be
\rho(r) = \frac{\rho_{\rm DZ}}{(r/\rs)^\alpha [1+(r/\rs)^{1/2}]^{2(3.5-\alpha)}}, 
\ee
where $\rho_{\rm DZ}$ is the density normalization, $\alpha$ is the asymptotic inner slope, defined by $\rho\propto r^{-\alpha}$ at $r\to0$, $\rs$ is a scale radius. 
The corresponding concentration parameter is $c\equiv \Rv/\rs$.

Our model inputs are the halo mass $\Mv$, the conventional concentration $c_2\equiv\Rv/r_{2}$, where $r_{2}$ is the radius at which $-\rmd\ln\rho/\rmd\ln r=2$, and the inner slope $s_1\equiv-\rmd\ln\rho/\rmd\ln r |_{r=0.01\Rv}$.
These quantities are related to the profile parameters through
\be
\Mv = \frac{4\pi\rho_{\rm DZ}\rs^3}{(3-\alpha)} \times g(c,\alpha),
\ee
where 
\be
g(\xi,\alpha) = \left(\frac{\xi^{1/2}}{1+\xi^{1/2}}\right)^{2(3-\alpha)}.
\ee
Using $\Mv=(4\pi/3)\Delta\rhoc\Rv^3$, the density normalization can be written as
\be
\rho_{\rm DZ} = \frac{c^3(3-\alpha)}{3g(c,\alpha)}\times\Delta \rhoc,
\ee
with $\Delta$ the virial overdensity. 
The concentration and inner-slope mappings are
\be
c_2 = c\left( \frac{1.5}{2-\alpha}\right)^2,
\ee
and 
\be
s_1 = \frac{\alpha+0.35\sqrt{c}}{1+0.1\sqrt{c}},
\ee
where the expression for $c_2$ applies for $\alpha<2$.
Finally, the enclosed mass is
\be
M(r) = \Mv \times \frac{g(x,\alpha)}{g(c,\alpha)}.
\ee

%-----------------------------------------------------------------

\section{Implementation of the MMW model} \label{app:MMW}

The model connects the scale radius of disk ($\rd$) to the angular momentum of the halo.
We write the halo angular momentum ($\Jv$) in terms of the spin parameter \citep{Peebles69},
\be\label{eq:Jv}
\Jv = \lambda |E|^{-1/2} G \Mv^{5/2},
\ee
where $E$ is the total energy of a virialized halo, and $\fc$ is the ratio of $E$ to the energy of a truncated singular isothermal sphere, $E_{\rm sing}=-G\Mv^{2}/(2\Rv)$.
We compute $\fc$ numerically from the halo profile,
\be
    \fc=\frac{E}{E_{\rm sing}}
       =\frac{4\pi\Rv}{\Mv^{2}}\int_{0}^{\Rv}\rhodm(r)\,\Mdm(r)\,r\,\dd r ,
\ee
where $\Mdm(r)$ is the dark-matter mass enclosed within radius $r$.
This numerical evaluation applies to any spherically symmetric profile.

If the disk retains a fraction $\jd$ of the halo angular momentum, then $J_{\rm d}=\jd \Jv$, where $J_{\rm d}$ is the disk angular momentum. 
The disk angular momentum computed directly from its definition is
\be
    \Jd=\int_{0}^{\infty}\Vc(r)\,r\,\Sigma_\rmd(r)\,2\pi r\,\dd r
    \equiv\Md\,\rd\,\Vv\,I(\rd),
    \label{eq:Jd}
\ee
where $I(\rd)$ is a dimensionless integral, given by
\be
I(\rd)\equiv\int_{0}^{\infty}\frac{\Vc(\rd u)}{\Vv}\,
    u^{2}\mathrm{e}^{-u}\,\dd u ,
\ee
with $\Vc(r)$ the circular velocity, $\Vv=(G\Mv/\Rv)^{1/2}$ the virial velocity, and $u\equiv r/\rd$.
By substituting the halo angular momentum in \eq{Jv} into $\Jd=\jd \Jv$ and equating the result with the disk integral in \Eq{Jd}, the implicit equation for the disk scale radius is given by
\be\label{eq:rd}
    \rd=\sqrt{2}\,\frac{\jd}{\md}\,\lambda\,\Rv\,\fc^{-1/2}\,I(\rd)^{-1}.
\ee

The circular velocity entering $I(\rd)$ receives contributions from both the disk and the dark-matter halo,
\begin{equation}
    \Vc^{2}(r)=\Vcd^{2}(r)+\Vcdm^{2}(r),
    \label{eq:Vc}
\end{equation}
where $\Vcd^2(r)=G\Md(<r)/r$ is the disk contribution and $\Vcdm^2(r)=G\Mdm(<r)/r$ is the dark-matter contribution, with disk mass enclosed within radius $r$ denoted as $\Md(<r)$.
The halo contribution is not simply that of the initial halo: disk formation deepens the central potential and pulls the dark matter inward, so the halo responds adiabatically to the disk.
We describe this response with adiabatic contraction.
Following \citet{Gnedin04}, we assume that the dark matter and baryons initially share the same Dekel-Zhao profile.
The baryons then cool and settle into the final exponential disk, and the remaining dark-matter fraction is $f_{\rm dm}=1-\md$.
We write $M(<r)$ for the total mass enclosed within radius $r$, and use subscripts i and f to denote the initial and final states, subscripts dm and d to denote the dark-matter and disk components, respectively.
In the standard adiabatic contraction model, which assumes circular orbits, the adiabatic invariant is $M(<r)r$.
A dark-matter shell initially at radius $r_{\rm i}$ moves to a final radius $r_{\rm f}$ such that
\be\label{eq:rM}
    r_{\rm i}\,\Mi(<r_{\rm i})=r_{\rm f}\,\Mf(<r_{\rm f}),
\ee
where $\Mf(<r_{\rm f})=\Mfd(<r_{\rm f})+\Mfdm(<r_{\rm f})$, and $\Mfdm(<r_{\rm f})=f_{\rm dm}\,\Mi(<r_{\rm i})$.
Dark-matter particles, however, follow eccentric orbits, for which $M(<r)r$ is not strictly conserved.
\citet{Gnedin04} showed that a better invariant is the product of the current radius and the mass enclosed within the orbit-averaged radius, $M(<\bar r)r$, where the orbit-averaged radius is well approximated by $\bar r=A(r/\Rv)^{w}\Rv$ with $A=0.85$ and $w=0.8$, calibrated against cosmological simulations.
Adopting this orbit-averaged form gives
\bad\label{eq:AC}
    r_{\rm i}\,\Mi(<\bar r_{\rm i})
    &=r_{\rm f}\left[f_{\rm dm}\,\Mi(<\bar r_{\rm i})
      +\Mfd(<\bar r_{\rm f})\right],\\
    y&\equiv\frac{r_{\rm f}}{r_{\rm i}}
      =\left[1-\md
      +\frac{\Mfd(< \overline{yr_{\rm i}})}{\Mi(<\bar r_{\rm i})}\right]^{-1},
\ead
where $\bar r_{\rm i}$ and $\bar r_{\rm f}$ are the orbit-averaged radii corresponding to $r_{\rm i}$ and $r_{\rm f}$, and $y$ is the contraction factor.
When computing the contraction, we approximate the disk as a spherical mass distribution with the same enclosed-mass profile.
We solve \Eq{AC} numerically on a logarithmic radial grid.
At each radius, the contraction factor $y$ is obtained by a damped fixed-point iteration, and the resulting enclosed dark-matter mass profile is represented by cubic interpolation.
In the evaluation, we use {\tt Numba} \citep{Lam15} to just-in-time compile the contraction kernel and accelerate the computation.

Because $I(\rd)$ depends on $\Vc$, which itself depends on $\rd$ through both the disk and its contraction, \Eq{rd} must be solved iteratively.
Starting from $\rd=0.03\Rv$, we construct the disk, recompute the contracted halo and $\Vc$, evaluate $I$, and update $\rd$ using a damped fixed-point step,
\bad\label{eq:update}
    \rd^{(n+1)} & =(1-\alpha)\,\rd^{\ast}+\alpha\,\rd^{(n)},\\
    \rd^{\ast} & =\sqrt{2}\,\frac{\jd}{\md}\,\lambda\,\Rv\,\fc^{-1/2}\frac{1}{I(\rd^{(n)})},
\ead
where $\alpha=0.5$ is the damping factor, $\rd^{\ast}$ is the undamped update, and $n$ is the iteration index.
The iteration is stopped when the relative change in $\rd$ falls below $10^{-4}$.
The converged solution provides the disk scale radius, the corresponding exponential disk, and the contracted dark-matter mass profile.

%-----------------------------------------------------------------

\section{Disk-instability threshold \& LRD regime for low-spin case} \label{app:LowSpinSFthreshold}

 \begin{figure}
    \centering
        \includegraphics[width=\linewidth]{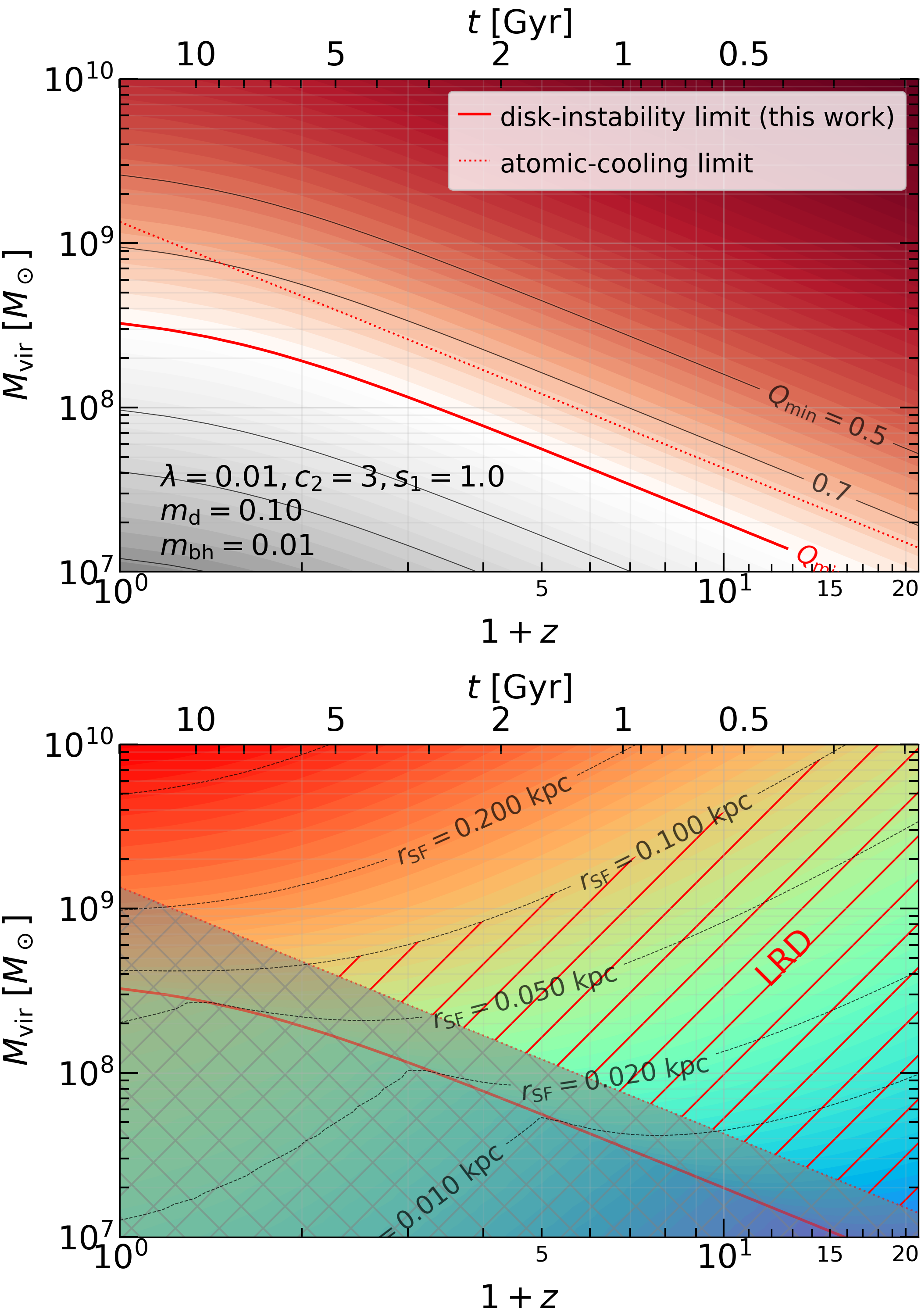}
    \caption{
   Similar to \Fig{SFthreshold}, but for a low spin parameter of $\lambda=0.015$. 
          }
    \label{fig:LowSpinSFthreshold}
\end{figure}

For typical halo structures, the mass threshold for disk instability exceeds the atomic-cooling limit. For low-spin halos, however, the atomic-cooling limit \eq{AtomicCoolingLimit} can be more restrictive, as illustrated in \Fig{LowSpinSFthreshold}.
Although the region satisfying $\rSF<0.1\kpc$ and $\Qmin<1$ has a narrow tail extending to $z=0$, imposing the atomic-cooling requirement confines the compact, star-forming regime, which we refer to as LRD-like here, to $z>1$.



\end{document}